\documentclass[a4paper,fleqn]{cas-dc}

\usepackage[authoryear]{natbib}

\graphicspath{{./figs/}}
\usepackage{amssymb}
\usepackage{amsmath}
\usepackage{subcaption}
\usepackage{lineno} 
\modulolinenumbers[5]
\usepackage{xcolor}

\hypersetup{colorlinks=true}
\hypersetup{linkcolor=blue}
\hypersetup{citecolor=blue}
\hypersetup{urlcolor=blue}

\usepackage[capitalize]{cleveref}

\usepackage{textcomp}
\usepackage{tabularx,colortbl}

\crefname{equation}{Eq.}{Eqs.}
\crefname{figure}{Fig.}{Figs.}
\crefname{chapter}{Chap.}{Chaps.}
\crefname{section}{Sec.}{Secs.}
\crefname{algorithm}{Alg.}{Algs.}
\crefname{table}{Tab.}{Tabs.}

\newcommand{\figWidth}{\columnwidth}

 \newcommand{\TPs}[1]{#1}
 \newcommand{\TP}[2]{#2}

\begin{document}
\let\WriteBookmarks\relax
\def\floatpagepagefraction{1}
\def\textpagefraction{.001}

\shorttitle{Reaction-dependent performance of bimodal catalyst supports}
\shortauthors{S. M\"uhlbauer et al.}  
\title [mode = title]{Reaction-dependent performance of bimodal catalyst supports}
\author[1]{Sebastian M\"uhlbauer}[]
\ead{sebastian.muehlbauer@fau.de}
\credit{Writing – original draft, Formal analysis, Data curation}
\affiliation[1]{organization={Institute for Multiscale Simulation, Friedrich-Alexander-Universit\"at Erlangen-N\"urnberg},
            addressline={Cauerstra{\ss}e 3}, 
            city={Erlangen},
            postcode={91058}, 
            state={Bavaria},
            country={Germany}}


\author[1]{Severin Strobl}[orcid=0000-0002-1636-5368]
\ead{severin.strobl@fau.de}
\credit{Writing – review \& editing, Formal analysis}

\author[2,1]{William T. Funkenbusch}[orcid=0009-0007-4586-790X]
\ead{wfunkenb@mit.edu}
\credit{Writing – review \& editing, Formal analysis}

\affiliation[2]{organization={Massachusetts Institute of Technology Department of Chemical Engineering},
            city={Cambridge},
            postcode={02139}, 
            state={MA},
            country={USA}}

\author[1]{Thorsten P\"oschel}[orcid=0000-0001-5913-1070]
\cormark[1]
\ead{thorsten.poeschel@fau.de}
\credit{Writing – review \& editing, Formal analysis, Conceptualization, Funding acquisition}
\cortext[1]{Corresponding author}

\begin{abstract}
Bimodal porous catalyst supports combine large pores for rapid reactant transport with smaller pores providing extensive reactive surface area. How this balance affects the choice of pore architecture depends on the reaction conditions and the criterion used to assess performance. We compare three experimentally inspired architectures using particle-based simulations with variable surface reactivity. Their ranking in reaction rate per total volume changes with reactivity: the hexagonal macropore structure performs best over an intermediate range, whereas the other architectures achieve higher rates at low reactivity. By contrast, the hexagonal structure gives the highest 
\TP{2}{computed rate per solid volume at the sampled reaction probabilities.}
Spatial concentration and reaction profiles reveal differences in reactant penetration and the distribution of surface reactions. The results demonstrate that selecting a bimodal catalyst support requires considering both surface reactivity and whether the objective is high volumetric productivity or efficient use of support material.
\end{abstract}

\begin{graphicalabstract}
\includegraphics{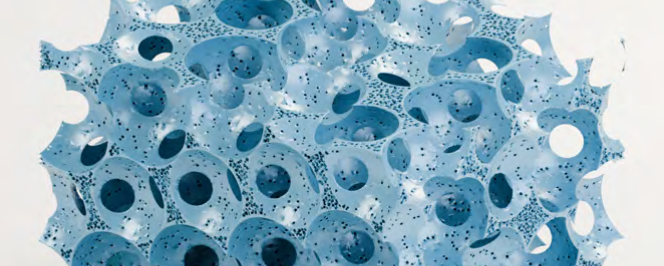}
\end{graphicalabstract}



\maketitle

\section{Introduction}
\label{sec:intro}

Porous catalyst supports must provide both accessible reactive surface and efficient transport of reactants and products. These requirements can compete: small pores provide a large internal surface but may restrict molecular transport, leaving part of the catalyst poorly utilized. The resulting interplay between diffusion and reaction has long been central to the description of heterogeneous catalysis \citep{Thiele1939,Dogu1998}. Hierarchically porous materials address this competition by combining smaller pores, which provide reactive surface, with larger pores that facilitate transport. Their effectiveness depends on how these pore populations are arranged and connected \citep{Yang2017, Peng2020, Hwang2021}.

\begin{figure}[pos=htbp]
  \centering
\includegraphics[width=\columnwidth]{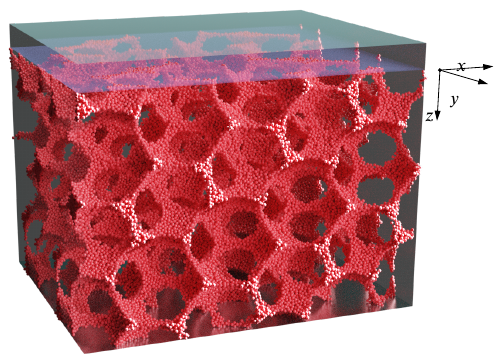}
  \caption{Model of the hexagonal macropore support.
Interconnected macropores are embedded in a packing of silica nanoparticles, combining large transport channels with smaller interparticle pores and a large internal surface. The empty region above the support separates it from the gas inlet boundary.}
  \label{fig:hexagonal structure}
\end{figure}

\begin{figure}[pos=htbp]
 \centering
 \begin{subfigure}[b]{0.43\figWidth}
  \includegraphics[width = \figWidth,bb=180 180 620 600,clip]{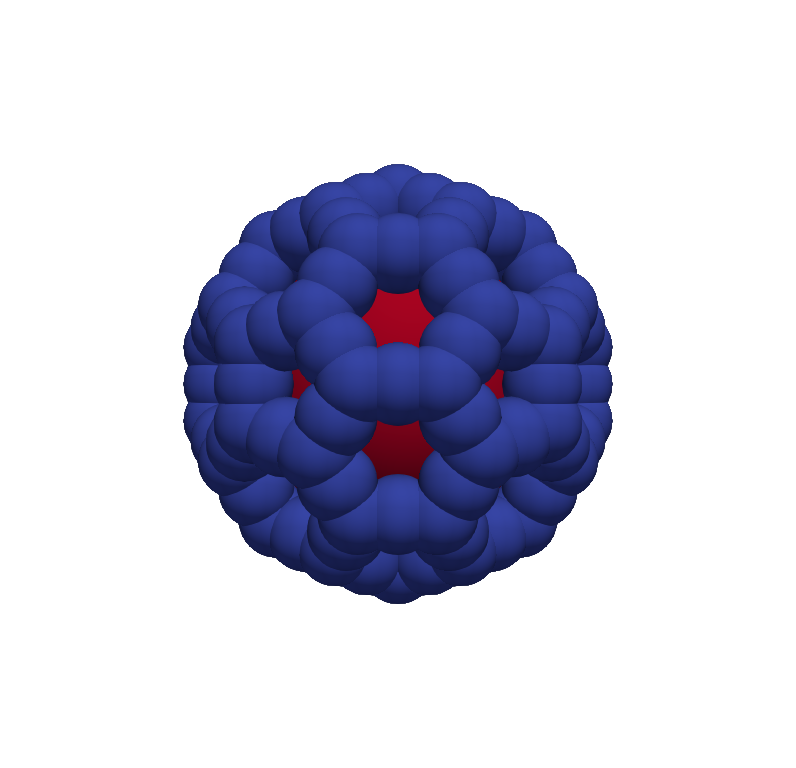}
  \caption{}
 \end{subfigure}
 \begin{subfigure}[b]{0.55\figWidth}
\includegraphics[width = \figWidth,bb=0 0 530 700,clip]{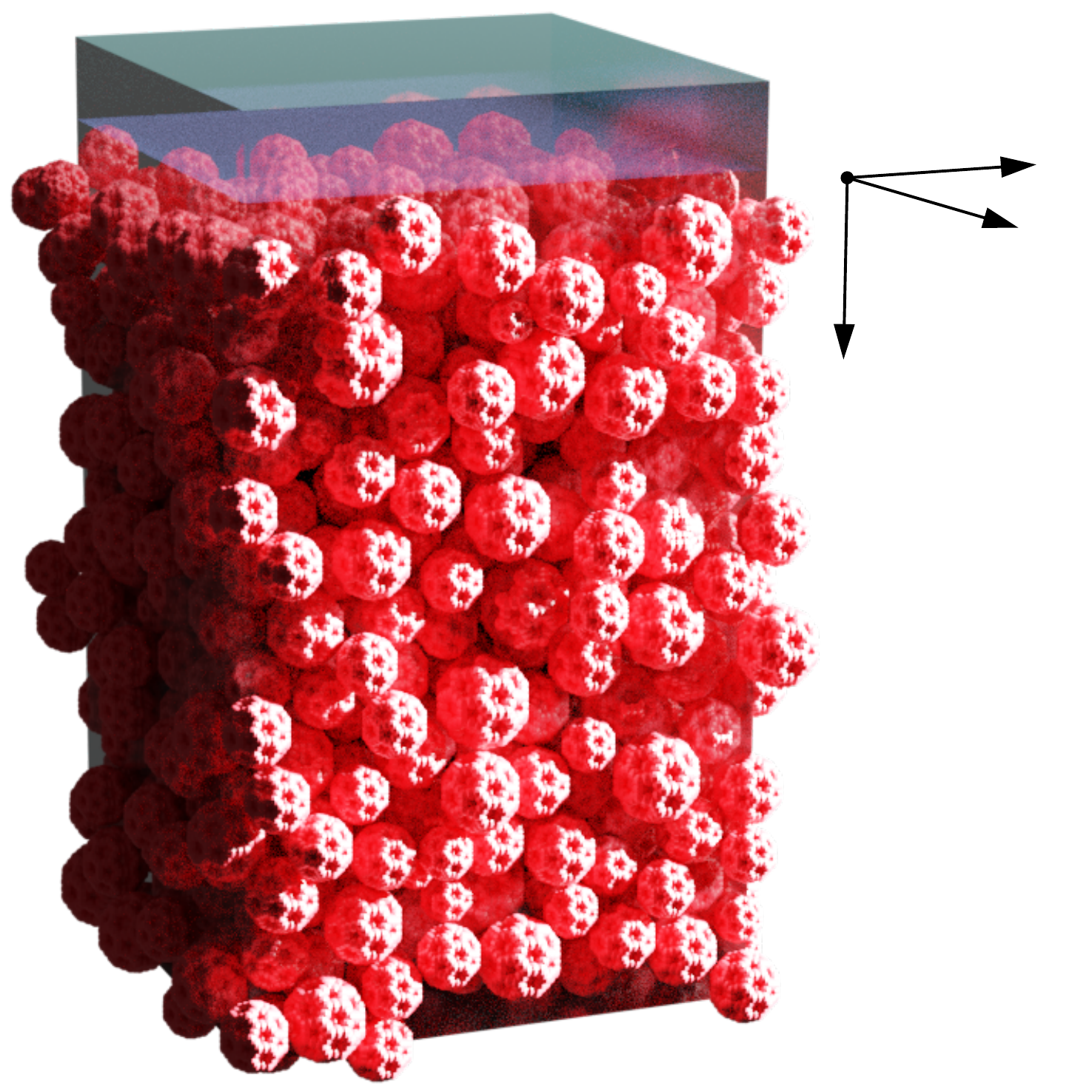}
  \caption{}
 \end{subfigure}
 \caption{Model of the porous-particle support.
(a) Elementary multisphere constructed from a truncated icosahedron.
(b) Packing of randomly oriented porous particles with a distribution of sizes, combining intraparticle pores with larger interparticle voids. The empty region above the packing separates it from the gas inlet boundary.}
 \label{fig:icosahedron structure}
\end{figure}

Advances in synthesis allow considerable control over pore sizes and  their spatial organization. Examples include liquid-crystalline and colloidal templating \citep{Sel2006}, ordered mesoporous carbons \citep{Lu2003}, independently tunable bimodal mesopores \citep{Sun2001}, emulsion templating \citep{Zhang2005, Binks2002}, and directional freezing \citep{Mukai2004, Zhang2007}. Of particular interest here are the macroporous structures with mesoporous walls introduced by \citet{Chai2004} and the porous silica nanoparticles synthesized by \citet{Nandiyanto2009}. These materials motivate the contrasting model structures shown in \cref{fig:hexagonal structure} and \cref{fig:icosahedron structure}: an interconnected macropore system within a nanoparticle packing and an assembly of particles containing smaller pores.
The availability of such structures raises the question of which pore architecture provides the highest catalytic performance under given reaction conditions. Previous studies have addressed this question through optimization of hierarchical catalysts \citep{WangCoppens2010}, pore-network simulations of reaction--diffusion processes \citep{Sadeghi2017, Moghaddam2020}, and analytical descriptions of transport and reaction in coupled pore populations \citep{Hwang2021}. Recent three-dimensional pore-network models additionally resolve intraparticle transport
with chemical reactions and heat transfer \citep{Fathiganjehlou2024}. These approaches establish that the benefit of a pore hierarchy depends on the balance between transport and intrinsic reaction kinetics. Consequently, a structure that performs well for a slowly reacting system need not retain its advantage when reactants are consumed rapidly.

A complementary approach is to represent the porous structure explicitly and simulate molecular transport and surface reactions within its pore space. Sphere-based representations provide a practical description of complex porous materials \citep{Buchele2024}, while particle-based methods permit transport and reactive boundary interactions to be treated within the same framework \citep{Bird1994, Strobl2017, Muehlbauer2019Thesis}. Related simulations of catalytic open-cell foams demonstrate the importance of resolving reactant availability and local surface utilization \citep{Muehlbauer2026Foams}. Here, we apply this approach to bimodal supports with substantially different pore arrangements.

We compare three model structures: a nanoparticle packing containing hexagonally arranged macropores, its carbon-replica counterpart, and a packing of porous particles represented by icosahedral multispheres. Gas transport is simulated using direct simulation Monte Carlo, and a first-order surface reaction is represented by a prescribed reaction probability upon contact with the solid. Applying the same reaction model to all structures allows their performance to be compared over a wide range of surface reactivities. We examine molecular free paths, reactant concentrations, and spatially resolved reaction rates to relate the overall conversion rate to the underlying pore structure.

The comparison uses two complementary measures: reaction rate per total support volume and reaction rate per solid volume. The first measures productivity within the available reactor space; the second measures productivity relative to the amount of support material. We show that the ranking of the structures depends on both surface reactivity and the chosen normalization. In particular, the hexagonal macropore structure provides the highest \TP{2}{computed} reaction rate per solid volume throughout the investigated range, although its advantage per total volume is restricted to part of that range. These results identify conditions under which a highly porous structure can improve catalytic productivity while reducing the required amount of support material.

\section{Model structures}
\label{sec:structures}

We consider three bimodal porous supports inspired by the materials of \citet{Chai2004} and \citet{Nandiyanto2009}. The models represent their characteristic structural motifs rather than exact reconstructions of experimental samples. All simulation domains have the same extent in the $z$-direction, $L_z=1.05\,\mu\mathrm{m}$, including an empty inlet region of thickness $90\,\mathrm{nm}$. The porous supports therefore have
a common thickness of $0.96\,\mu\mathrm{m}$. Porosities and structural transport statistics are evaluated within the porous region, excluding the empty inlet region.

\TP{6}{For all three structures, $z=0$ is a fixed reference plane located $90\,\mathrm{nm}$ below the upper domain boundary, with $z$ increasing into the support. This plane defines the nominal upper support surface, independently of the local surface roughness and the tilt of the macropore arrangement. The support region extends from $z=0$ to $z=0.96\,\mu\mathrm{m}$.}

\subsection{Hexagonal macropore support}
\label{sec:hexagonal}

The first structure consists of interconnected macropores within a packing of silica nanoparticles (\cref{fig:hexagonal structure}). It represents the porous silica framework used as an intermediate template for the macroporous carbon materials of \citet{Chai2004}.

We first generate a packing of spheres with diameter $12\,\mathrm{nm}$ by ballistic deposition~\citep{Topic2016}, using periodic boundaries in the $x$- and $y$-directions. The initial packing has a porosity of $0.40$. A hexagonal arrangement of overlapping spheres with diameter $330\,\mathrm{nm}$ is then removed from the solid phase to create interconnected macropores. The remaining interparticle voids provide the smaller pores.

The macropore arrangement is slightly tilted about the $y$-axis to produce openings of different sizes at the upper surface. The tilt and domain dimensions are chosen to preserve periodicity in the transverse directions. The domain dimensions are $L_x=1.35\,\mu\mathrm{m}$ and $L_y=1.08\,\mu\mathrm{m}$. The resulting support has a porosity of $0.9388$ and is represented by approximately $96\,000$ spheres.

\subsection{Carbon-replica support}
\label{sec:replica}

The second structure represents the carbon replica obtained by filling the interparticle pores of the silica framework with carbon and subsequently removing the silica nanoparticles \citep{Chai2004}.

In the model, the nanoparticle packing is inverted: the volumes occupied by the original silica spheres become accessible to the gas, whereas the space between them becomes solid. The diameters of the resulting spherical pores are increased uniformly by $10\%$, from $12$ to $13.2\,\mathrm{nm}$, to connect neighboring pores. The hexagonal macropore arrangement and the simulation domain dimensions are retained. 
\TP{2}{The porosity averaged over the full support thickness of $0.96\,\mu\mathrm{m}$, excluding the empty inlet region, is $0.9188$. Within the common reaction-rate evaluation region, $0\leq z\leq0.9\,\mu\mathrm{m}$, the average porosity is $0.9189$.}

This construction provides a comparison between supports with the same macropore arrangement but different structures of the porous walls.

\subsection{Porous-particle support}
\label{sec:porous-particles}

The third structure is inspired by the porous silica nanoparticles of \citet{Nandiyanto2009}. Each particle is represented by a multisphere \TP{1}{comprising 151 constituent spheres,} constructed from a truncated icosahedron (\cref{fig:icosahedron structure}). Spheres of equal \TP{1}{radius $R_{\text{s}}$ are placed at the 60 vertices and 90 edge midpoints of a truncated icosahedron. The distance from the particle center to a vertex is approximately $4.907R_{\text{s}}$.} A central sphere \TP{1}{of radius $4.747R_{\text{s}}$ completes the multisphere. These relative dimensions are determined from the stored structures used in the simulations.}

To generate the support, we first produce a packing of spherical particle envelopes by ballistic deposition \citep{Topic2016}. Their mean envelope radius is $41\,\mathrm{nm}$, with a standard deviation of $6.72\,\mathrm{nm}$. Each envelope is then replaced by a randomly oriented multisphere, scaled so that its vertex spheres are internally tangent to the envelope.

The resulting packing combines smaller intraparticle pores with larger interparticle voids. Its transverse dimensions are $L_x=L_y=0.60\,\mu\mathrm{m}$, its porosity is $0.5607$, and it contains approximately $118\,000$ constituent spheres. The different transverse areas of the three supports are accounted for when normalizing their reaction rates. The reported porosity is averaged over the full support thickness of $0.96\,\mu\mathrm{m}$, excluding the empty inlet region.

\subsection{Structural characterization}
\label{sec:structural-characterization}
\begin{figure}[pos=htbp]
    \centering
    \includegraphics[width=\columnwidth]{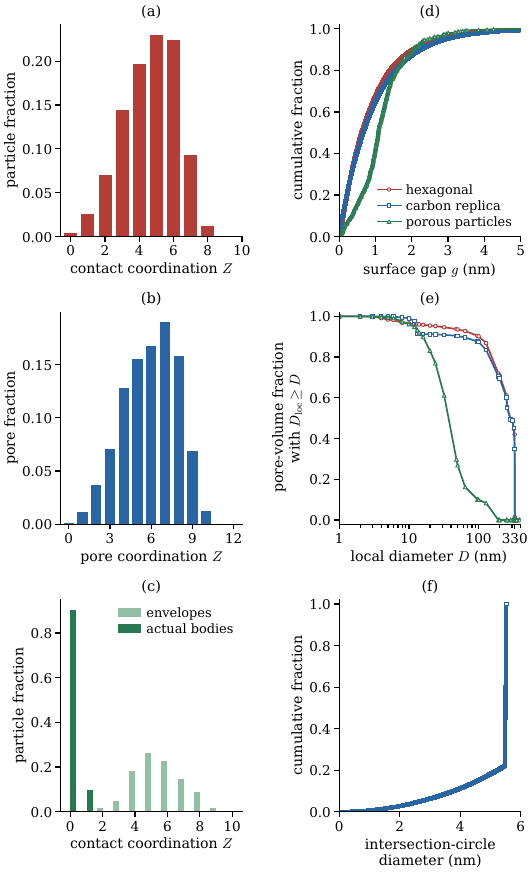}
\caption{\TP{1}{Structural characterization of the simulated supports. (a) Nanoparticle contact coordination in the hexagonal macropore support. (b) Small-pore coordination in the carbon replica, counting connections to other small pores. (c) Contact coordination of spherical envelopes and actual multisphere bodies in the porous-particle support. (d) Cumulative distributions of the surface gap to the nearest neighbor outside the contact or connection set. (e) Pore-volume fraction with local pore diameter $D_{\text{loc}}\geq D$; symbols indicate the sampled diameters, and connecting lines guide the eye. (f) Cumulative distribution of pairwise intersection-circle diameters between small replica pores; all 265225 values are shown as densely superposed markers without connecting lines. In (d,e), red, blue, and green denote the hexagonal macropore, carbon-replica, and porous-particle supports, respectively.}}
\label{fig:structural-characterization}
\end{figure}
The structural descriptors in \cref{fig:structural-characterization} are calculated from the stored structures used in the DSMC simulations. The common evaluation region is $0\leq z<0.9\,\mu\mathrm{m}$. Particle-based statistics sample particle or pore centers within this region and include stored neighbors outside it. For the porous-particle support, the sample comprises 586 particles after excluding four particles from both the sampled set and the neighbor lists. Pore-space distributions refer to the complete simulated structure.

Solid contacts are identified using a surface-gap tolerance of $0.02\,\mathrm{nm}$, whereas two small spherical pores are connected if their volumes intersect. The mean nanoparticle contact coordination is $4.63$, and the mean number of connected small-pore neighbors in the carbon replica is $5.93$ (\cref{fig:structural-characterization}(a,b)). For the porous-particle support, the mean coordination decreases from $5.50$ for the spherical envelopes to $0.097$ for the actual multisphere bodies; $90.3\%$ of the sampled bodies have no direct body contact (\cref{fig:structural-characterization}(c)). Thus, neighboring envelopes generally do not imply contact between the enclosed porous bodies. These coordination numbers describe different physical objects and should not be interpreted as a common measure of transport connectivity.

The gap distributions in \cref{fig:structural-characterization}(d) describe the minimum surface separation from each sampled object to a neighbor outside its contact or connection set. The median gaps are $0.615\,\mathrm{nm}$ for the nanoparticles, $0.663\,\mathrm{nm}$ for the small replica pores, and $1.077\,\mathrm{nm}$ for the porous particles. These object-to-object separations are distinct from pore-throat diameters.

For a common pore-space descriptor, we use the local pore diameter $D_{\text{loc}}$, defined as the diameter of the largest sphere contained in the pore space that covers the point under consideration \citep{Hildebrand1997}. We approximate this quantity on a grid with $1.5\,\mathrm{nm}$ spacing using 35 trial sphere radii. The spheres are confined to the complete simulation domain; the two evaluation planes are not treated as additional walls. Panel (e) shows the fraction of pore volume with $D_{\text{loc}}\geq D$. The fractions with $D_{\text{loc}}\geq100\,\mathrm{nm}$ are approximately $90.2\%$, $87.4\%$, and $10.0\%$ for the hexagonal macropore, carbon-replica, and porous-particle supports, respectively. These distributions quantify the contrasting void sizes within the finite simulation domains; they include all pore space and do not establish its accessibility from the inlet.

The openings between pairs of small replica pores provide an additional descriptor (\cref{fig:structural-characterization}(f)). For two spherical pores of radius $R_{\text{p}}$ and center separation $s$, the diameter of their intersection circle is
\begin{equation}
d_{\text{open}}=2\sqrt{R_{\text{p}}^2-\frac{s^2}{4}}.
\label{eq:pore-opening}
\end{equation}
Originally contacting nanoparticles have $s\approx12\,\mathrm{nm}$. Increasing the pore radius to $R_{\text{p}}=6.6\,\mathrm{nm}$ therefore produces openings near $d_{\text{open}}=5.50\,\mathrm{nm}$. Approximately $77\%$ of the evaluated openings lie between $5.48$ and $5.53\,\mathrm{nm}$, explaining the steep increase of the cumulative distribution. Smaller openings correspond to larger center separations. All 265225 values are plotted as individual square markers without connecting lines; their dense superposition produces the apparently thick blue curve. The intersection-circle diameters characterize pairwise openings, which can be enlarged by additional intersecting pores.

\section{Simulation methods}
\label{sec:methods}

\subsection{Gas dynamics}
\label{sec:gas-dynamics}

Gas dynamics is simulated using direct simulation Monte Carlo (DSMC)~\citep{Bird1994}. The solid boundaries are represented by constructive solid geometry, allowing the sphere-based supports to be described through sphere centers, radii, and Boolean operations \citep{Maentylae1987,Strobl2017}. This representation separates the description of the solid surfaces from the collision cells used for intermolecular collisions.

All simulations are isothermal at $T=700\,\mathrm{K}$, with a reference pressure of $P=100\,\mathrm{kPa}\approx 0.987\,\mathrm{atm}$. The molecular mass and collision diameter are $m=4.65\times10^{-26}\,\mathrm{kg}$ and $d_{\text{coll}}=3.8\times10^{-10}\,\mathrm{m}$, respectively, corresponding to carbon monoxide. Cubic collision cells have a side length of $\Delta x=15\,\mathrm{nm}$, and the time step is $\Delta t=4.75\times10^{-12}\,\mathrm{s}$. Intermolecular collisions are modeled as elastic hard-sphere collisions, and the gas obeys the ideal-gas equation of state. A collision cell typically contains approximately 20 DSMC simulation particles.

The upper domain boundary is open and connected to a reservoir containing only species $A$ at $P=100\,\mathrm{kPa}$ and $T=700\,\mathrm{K}$, with zero mean flow velocity. Molecules leaving the domain through this boundary are removed, while incoming molecules of species $A$ are sampled from the reservoir population. The lateral and lower domain boundaries are thermal walls at $T=700\,\mathrm{K}$. Upon contact with a wall, a molecule is assigned a new velocity vector whose normal and tangential components are sampled from their respective thermal distributions at the wall temperature. The periodicity used to construct the support structures therefore does not imply periodic boundary conditions for gas motion.

The mean molecular velocity is
\begin{equation}
  \overline{v}
  =\sqrt{\frac{8k_{\text{B}}T}{\pi m}}
  =727.5\,\mathrm{m\,s^{-1}},
  \label{eq:mean-speed}
\end{equation}
where $k_{\text{B}}$ is the Boltzmann constant. The corresponding mean distance traveled within one time step is $\overline{v}\Delta t=3.46\,\mathrm{nm}$. For comparison, the ideal-gas mean free path is
\begin{equation}
  \lambda_{\text{gas}}
  =\frac{k_{\text{B}}T}  {\sqrt{2}\,\pi d_{\text{coll}}^2P}  
  \simeq150.6\,\mathrm{nm}.
  \label{eq:gas-free-path}
\end{equation}
The molecular mean free path is therefore comparable to relevant pore dimensions, so both intermolecular and wall collisions contribute to transport within the supports.

\subsection{Surface reaction}
\label{sec:surface-reaction}

We consider an irreversible surface reaction,
\begin{equation}
  A\longrightarrow B,
  \label{eq:surface-reaction}
\end{equation}
represented by a prescribed reaction probability $p_{\text{react}}$. Whenever a molecule of species $A$ collides with the exposed solid surface, it is converted into species $B$ with probability $p_{\text{react}}$. The surface is inert toward $B$, and the reverse reaction is neglected. The same thermal wall rule is applied at the support surface at $T=700\,\mathrm{K}$, in addition to the probabilistic conversion of species $A$ into species $B$. 

Both species have the same molecular mass and collision diameter. Conversion therefore changes the species identity without changing the molecular parameters governing gas transport. The model isolates the competition between reactant transport and surface reactivity; detailed chemical kinetics, adsorption, and thermal feedback are not included.

The reaction probability is varied from $10^{-6}$ to $1$. 
\TP{5}{The expected local molar reaction flux is
\begin{equation}
  j_{\text{react}}=p_{\text{react}}J_{A,\text{in}},
  \label{eq:reaction-flux}
\end{equation}
where $J_{A,\text{in}}$ is the incident molar flux of species $A$ onto the solid surface. Assuming a local Maxwell--Boltzmann velocity distribution of species $A$ with zero mean flow velocity, kinetic theory gives $J_{A,\text{in}}=c_A\overline{v}/4$~\citep{Bird1994}, where $c_A$ denotes the local molar concentration. The corresponding first-order surface rate law is $j_{\text{react}}=k_{\text{s}}c_A$, with
\begin{equation}
  k_{\text{s}}=\frac{p_{\text{react}}\overline{v}}{4}
  =p_{\text{react}}\sqrt{\frac{k_{\text{B}}T}{2\pi m}}.
  \label{eq:surface-rate-coefficient}
\end{equation}
For the present temperature and molecular mass, $\overline{v}=727.5\,\mathrm{m\,s^{-1}}$, so the investigated probability range corresponds, under this assumption, to surface reaction rate coefficients from $1.82\times10^{-4}$ to $1.82\times10^{2}\,\mathrm{m\,s^{-1}}$. The local velocity distribution may deviate from the assumed distribution near strongly reactive surfaces. The simulations apply the reaction probability directly to individual surface collisions and do not rely on this conversion. Increasing $p_{\text{react}}$ strengthens reactant depletion near accessible surfaces and can restrict penetration into the support.
}

\TPs{Gas--surface reaction studies illustrate the broad range of physically relevant probabilities. For methane dissociation on reconstructed Pt(110), \citet{Wei2023} discuss experimental sticking probabilities of order $10^{-6}$--$10^{-7}$ at an incident energy of approximately $10\,\mathrm{kJ\,mol^{-1}}$. At room temperature, \citet{Yeo1997} report an initial dissociative sticking probability of approximately $0.05$ for oxygen on planar Pt(111) regions and an initial reactive sticking probability of approximately $0.70$ for CO on oxygen-precovered Pt(111). These examples illustrate low, intermediate, and high probabilities under different experimental conditions; they do not constitute a parameterization of the present reaction at $700\,\mathrm{K}$. In particular, reactive sticking is not generally identical to immediate conversion into a desorbing product. Here, $p_{\text{react}}$ is a prescribed, coverage-independent conversion probability used to compare support architectures under identical reaction rules; $p_{\text{react}}=1$ represents conversion at every reactant--surface collision.
}

Initially, the simulation domain contains only product molecules, and reactant molecules are supplied through the upper inlet boundary. Each simulation comprises $50\,000$ time steps, corresponding to $237.5\,\mathrm{ns}$. The approach to steady state was assessed by inspecting the time evolution of the total reaction rate. An approximately stationary state was reached after $10\,000$ steps across the investigated range of reaction probabilities. 
\TP{4}{The reported reaction rates correspond to averages over the final three stored output blocks. According to the retained sampling settings, each block comprises $10\,000$ time steps, giving a nominal averaging interval of $95\,\mathrm{ns}\leq t\leq237.5\,\mathrm{ns}$.}

\TP{4}{The available data contain one retained simulation record for each combination of support and reaction probability. Independent repeat runs and complete time-resolved spatial fields are not available for a retrospective assessment of statistical uncertainty. The temporal variation of the retained full-domain block averages does not provide confidence intervals for the spatial profiles or the rates restricted to the common evaluation region. Small differences in computed productivity between supports are therefore not regarded as statistically established.}

\subsection{Free-path statistics}
\label{sec:free-path-statistics}
To characterize molecular motion within the pore space, we record the distances traveled between consecutive intermolecular collisions or collisions with the support surface. Contacts with the outer domain walls do not terminate the recorded free path. The empty inlet region is excluded from this analysis.

For each support, we determine the free-path distribution and its mean, $\ell$. We also report the associated kinetic transport estimate
\begin{equation}
  D_{\text{kin}}=\frac{1}{3}\ell\,\overline{v}\,.
  \label{eq:kinetic-transport}
\end{equation}
This estimate characterizes the collision length scale but does not explicitly account for correlations between successive displacements or the tortuosity of the pore space. It is therefore used as a comparative transport descriptor rather than an independently measured macroscopic effective diffusivity.

\subsection{Reactant fraction}
\label{sec:reactant-fraction}

The normalized reactant concentration is expressed as the molecular number fraction of species $A$. For the profiles resolved along $z$, the simulation particles of each species are counted within each transverse slice, giving
\begin{equation}
  x_A(z,t)=\frac{N_A(z,t)}{N_A(z,t)+N_B(z,t)}\,,
  \label{eq:reactant-fraction}
\end{equation}
where $N_A(z,t)$ and $N_B(z,t)$ denote the numbers of simulation particles of the respective species in the slice. Counts are summed over all collision cells within the slice before forming the ratio. No correction for the volume occupied by the solid within individual cells is applied. For the concentration cross-sections, the same number fraction is evaluated locally within each collision cell.

\subsection{Reaction-rate normalization}
\label{sec:normalization}

Reaction rates are compared within the common evaluation region 
\TP{6}{$0\leq z\leq0.9\,\mu\mathrm{m}$, measured from the fixed reference plane defined in \cref{sec:structures}.} 
The remaining lower part is excluded because the porous-particle packing exhibits an increase in porosity near the lower domain boundary. The same evaluation depth is used for all three supports.

Let $\dot{N}_{\text{react}}$ denote the number of physical molecular conversions per unit time within the evaluation region. 
Simulation reaction counts are converted to physical molecular conversion rates using the statistical weight of the DSMC particles before conversion to molar units.
%
The corresponding molar conversion rate is $\dot{n}_{\text{react}}=\dot{N}_{\text{react}}/N_{\text{Av}}$, where $N_{\text{Av}}$ is the Avogadro constant. We define the reaction rate per total volume as
\begin{equation}
  r_{\text{tot}}=\frac{\dot{n}_{\text{react}}}{V_{\text{tot}}}, \qquad V_{\text{tot}}=L_xL_yL_{\text{eval}},
  \label{eq:rate-total-volume}
\end{equation}
where $L_{\text{eval}}=0.9\,\mu\mathrm{m}$. This normalization accounts for the different transverse areas of the supports and measures productivity per occupied volume.

The reaction rate per solid volume is 
\begin{equation}
  r_{\text{solid}}
  =\frac{\dot{n}_{\text{react}}}{V_{\text{solid}}},
  \label{eq:rate-solid-volume}
\end{equation}
with
\begin{equation}
  V_{\text{solid}}
  =L_xL_y\int_0^{L_{\text{eval}}}
    \left[1-\varepsilon(z)\right]\,\mathrm{d}z,
  \label{eq:solid-volume}
\end{equation}
where $\varepsilon(z)$ is the porosity averaged over transverse slices. The solid volume is evaluated within the same region as the reaction count. 
\TP{6}{Partially filled slices near $z=0$ contribute according to their actual solid fraction.} 
This second measure quantifies productivity relative to the amount of support material; it does not directly measure productivity per mass of active catalyst.

\TP{2}{Porosities and solid volumes are calculated directly from the stored sphere geometries. Sampling points distributed throughout the computational domain are classified as belonging to the solid or pore space using the sphere positions, radii, and Boolean operations. For the carbon replica, the pore space is the union of the inverse spheres and the solid is its complement within the simulation domain, with intersections counted only once. Within each transverse slice of thickness $15\,\mathrm{nm}$, the porosity is estimated as the fraction of sampling points belonging to the pore space. The complementary fraction, multiplied by the slice volume, gives its solid-volume contribution.}

\TP{2}{The sampling points are generated using Sobol sequences, which provide an even spatial coverage of the domain. Four independently randomized, or scrambled, sequences are used, each containing $2^{22}$ points. Scrambling produces different point sets while preserving their even spatial coverage. The reported porosities and solid volumes are the means of the four resulting estimates. The variation among these estimates is used to calculate the standard error of their mean, providing an estimate of the numerical integration uncertainty.}

\TP{2}{The average porosities within the common evaluation region are $0.9388$, $0.9189$, and $0.5585$ for the hexagonal macropore, carbon-replica, and porous-particle supports, respectively. For the carbon replica, the estimated standard error of the porosity obtained from the four independent scramblings is $3.6\times10^{-5}$. This value quantifies numerical integration uncertainty, not statistical uncertainty of the DSMC reaction rates. Integrated reaction rates are obtained from the archived depth-resolved profiles by averaging the $60$ equal-volume slices within the same evaluation region.
}

\subsection{Surface-area characterization}
\label{sec:surface-area}

We estimate the inlet-accessible surface area $A_{\text{acc}}$, defined as the solid--gas interface bordering pore space connected to the open inlet. Connectivity is assessed within the full simulation domain, whereas the reported areas and volumes refer to the common evaluation region $0\leq z\leq0.9\,\mu\mathrm{m}$. The specific surface areas are
\begin{equation}
  a_{\text{tot}}=\frac{A_{\text{acc}}}{V_{\text{tot}}},
  \qquad
  a_{\text{solid}}=\frac{A_{\text{acc}}}{V_{\text{solid}}}.
  \label{eq:specific-surface-areas}
\end{equation}
Depth-dependent values are obtained by applying these definitions to transverse slices of thickness $15\,\mathrm{nm}$. Integrated values are calculated from the integrated areas and volumes.

Surface areas are estimated by area-weighted randomized sampling directly on the spherical interfaces. Only exposed surface points within the evaluation region are retained, so buried interfaces are excluded and intersections are not counted twice. Domain walls and artificial cut faces are not included as catalytic surface. Four independent randomizations are used to estimate numerical integration uncertainty.

For the carbon replica, inlet connectivity is determined from the intersection graph of the pore spheres within the simulation domain. Isolated pore surfaces account for approximately $0.084\%$ of the exposed evaluation-region area and are excluded. For the other supports, inlet-connected paths are constructed through neighboring grid nodes separated by $1.5\,\mathrm{nm}$ and having a clearance greater than $0.75\,\mathrm{nm}$ from the solid. Segments connecting sampled surface points to this network are checked against the original sphere geometry. Points whose connection cannot be established are treated as unresolved rather than classified as inaccessible. Their estimated area contributions are below $0.11\%$ and $0.03\%$ for the hexagonal and porous-particle supports, respectively, and are retained as geometric ranges. These ranges are distinct from numerical quadrature uncertainty and statistical uncertainty of the DSMC results.

\section{Results and discussion}
\label{sec:results}

\subsection{Free-path distributions and transport estimates}
\label{sec:transport-results}

The mean free paths and the corresponding kinetic transport estimates are summarized in \cref{tab:transport}. 
In the empty reference domain, the measured mean free path is $146.5\,\mathrm{nm}$, approximately $2.8\%$ below the ideal-gas value of $150.6\,\mathrm{nm}$ from \cref{eq:gas-free-path}. Introducing the porous supports substantially reduces the distances traveled between collisions. The hexagonal macropore and carbon-replica supports have nearly identical mean free paths, $53.9$ and $54.1\,\mathrm{nm}$, respectively, whereas the porous-particle support gives $31.9\,\mathrm{nm}$.

For an additional comparison of collision length scales, we separate the contributions of intermolecular and wall collisions through the approximate relation
\begin{equation}
  \frac{1}{\ell}
  =\frac{1}{\ell_0}+\frac{1}{\ell_{\text{wall}}},
  \label{eq:wall-collision-length}
\end{equation}
where $\ell_0=146.5\,\mathrm{nm}$ is the measured mean free path in the empty reference domain. This relation assumes additive collision frequencies per unit path length. The inferred wall-collision length $\ell_{\text{wall}}$ is a collision-based structural descriptor rather than a directly measured pore diameter.

\begin{table}[pos=htbp]
\centering
\setlength{\tabcolsep}{4pt}
\begin{tabular}{lrrr}
\toprule
Support & $\ell~~$ & $\ell_{\text{wall}}$ & $D_{\text{kin}}~~~~$ \\
 & $[\mathrm{nm}]$ & $[\mathrm{nm}]$ & $[10^{-6}\,\mathrm{m^2\,s^{-1}}]$ \\
\midrule
empty reference       & 146.5 & --   & 35.5 \\
hexagonal macropores   & 53.9  & 85.3 & 13.1 \\
carbon replica        & 54.1  & 85.8 & 13.1 \\
porous particles      & 31.9  & 40.8 & 7.74 \\
\bottomrule
\end{tabular}
\caption{Mean free paths $\ell$, inferred wall-collision lengths $\ell_{\text{wall}}$ from \cref{eq:wall-collision-length}, and kinetic transport estimates $D_{\text{kin}}$ from \cref{eq:kinetic-transport}. The empty inlet region is excluded from the analysis.}
\label{tab:transport}
\end{table}

\begin{figure}[pos=htbp]
\centering
\begin{subfigure}[b]{0.48\linewidth}
\centering
\includegraphics[width=\linewidth]{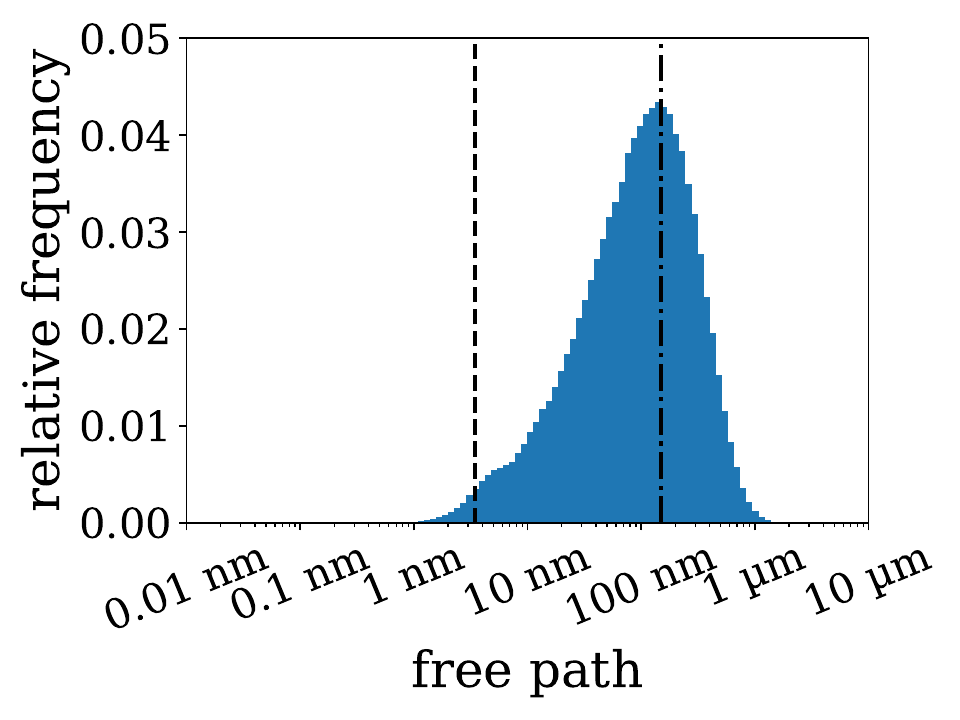}
\caption{}
\end{subfigure}
\hfill
\begin{subfigure}[b]{0.48\linewidth}
\centering
\includegraphics[width=\linewidth]{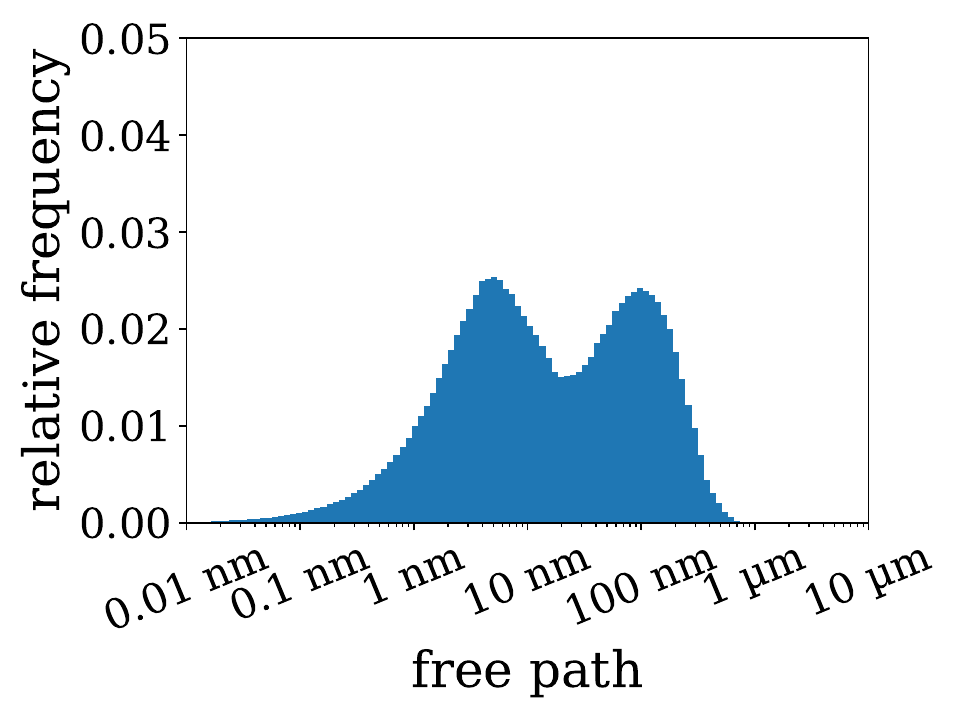}
\caption{}
\end{subfigure}

\medskip
\begin{subfigure}[b]{0.48\linewidth}
\centering
\includegraphics[width=\linewidth]{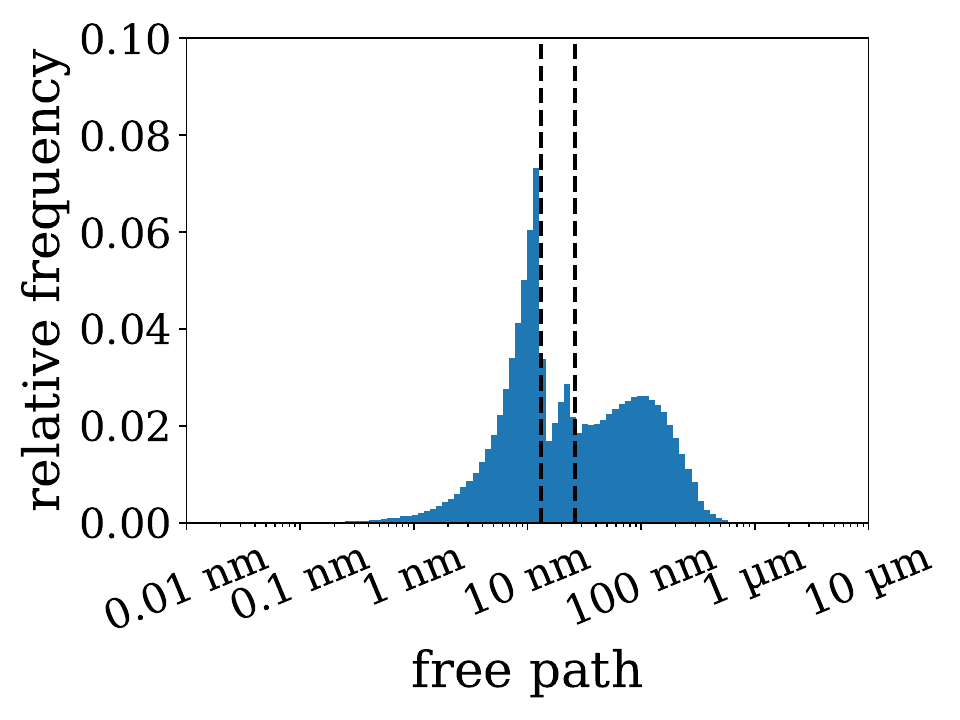}
\caption{}
\end{subfigure}
\hfill
\begin{subfigure}[b]{0.48\linewidth}
\centering
\includegraphics[width=\linewidth]{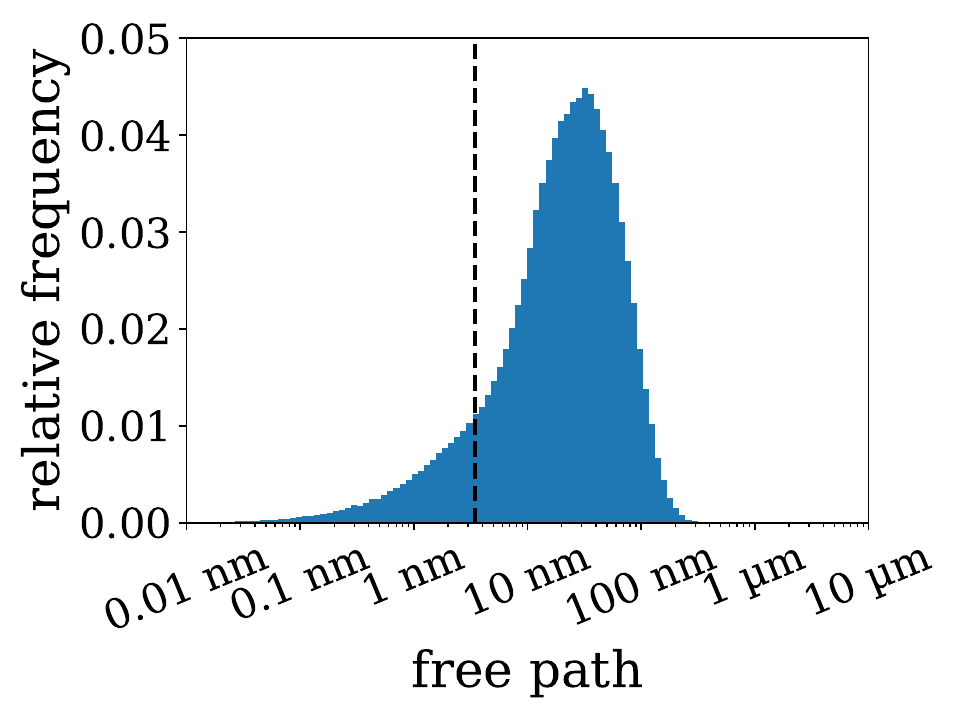}
\caption{}
\end{subfigure}
\caption{Free-path distributions in (a) the empty reference domain, (b) the hexagonal macropore support, (c) the carbon-replica support, and (d) the porous-particle support. Dashed vertical lines in (a) and (d) indicate the mean distance traveled in one time step, $\overline{v}\Delta t=3.46\,\mathrm{nm}$. The dash-dotted line in (a) marks the ideal-gas mean free path. Dashed lines in (c) indicate multiples of the spherical mesopore diameter, $13.2\,\mathrm{nm}$.}
\label{fig:FP histograms}
\end{figure}

Although the mean free paths of the hexagonal macropore and carbon-replica supports differ by less than $0.4\%$, their distributions exhibit distinct features (\cref{fig:FP histograms}). Thus, the mean alone does not capture the differences in molecular motion associated with their contrasting porous walls.

The empty-domain distribution in \cref{fig:FP histograms}(a) exhibits a shoulder near $\overline{v}\Delta t$. This feature reflects the discrete scheduling of intermolecular collisions in DSMC, which are evaluated at successive time steps rather than continuously. The associated distance is a numerical scale and should not be interpreted as a structural feature of the pore space.

The hexagonal macropore support exhibits two prominent maxima (\cref{fig:FP histograms}(b)), consistent with shorter paths within the nanoparticle packing and longer paths within the macropores. Most paths remain below the macropore diameter of $330\,\mathrm{nm}$, while the interconnected macropore network permits some longer trajectories.

The carbon-replica distribution contains three distinct maxima (\cref{fig:FP histograms}(c)). The two maxima at shorter distances are consistent with motion within individual spherical mesopores and passages between neighboring mesopores. The broader maximum at longer distances is associated with motion through the macropores. Inverting the porous walls therefore changes the distribution of collision distances substantially, despite leaving its mean almost unchanged.

The porous-particle support does not exhibit a clearly resolved bimodal free-path distribution (\cref{fig:FP histograms}(d)). The distribution of particle sizes and random orientations may broaden the contributions from intraparticle and interparticle voids, obscuring separate maxima. More generally, distinct structural pore populations need not produce distinct maxima in a free-path distribution, which also depends on connectivity, trajectory direction, and intermolecular collisions.

The free-path distributions reveal differences in molecular motion that are obscured by the nearly identical mean values for the hexagonal macropore and carbon-replica supports. We next examine how these contrasting structures affect reactant penetration and surface reaction rates.

\subsection{Reactant penetration and spatial reaction profiles}
\label{sec:spatial-reaction}

\begin{figure}[pos=htbp]
 \centering
 \begin{subfigure}[b]{0.66\figWidth}
  \includegraphics[height = 0.75\figWidth, angle=180]{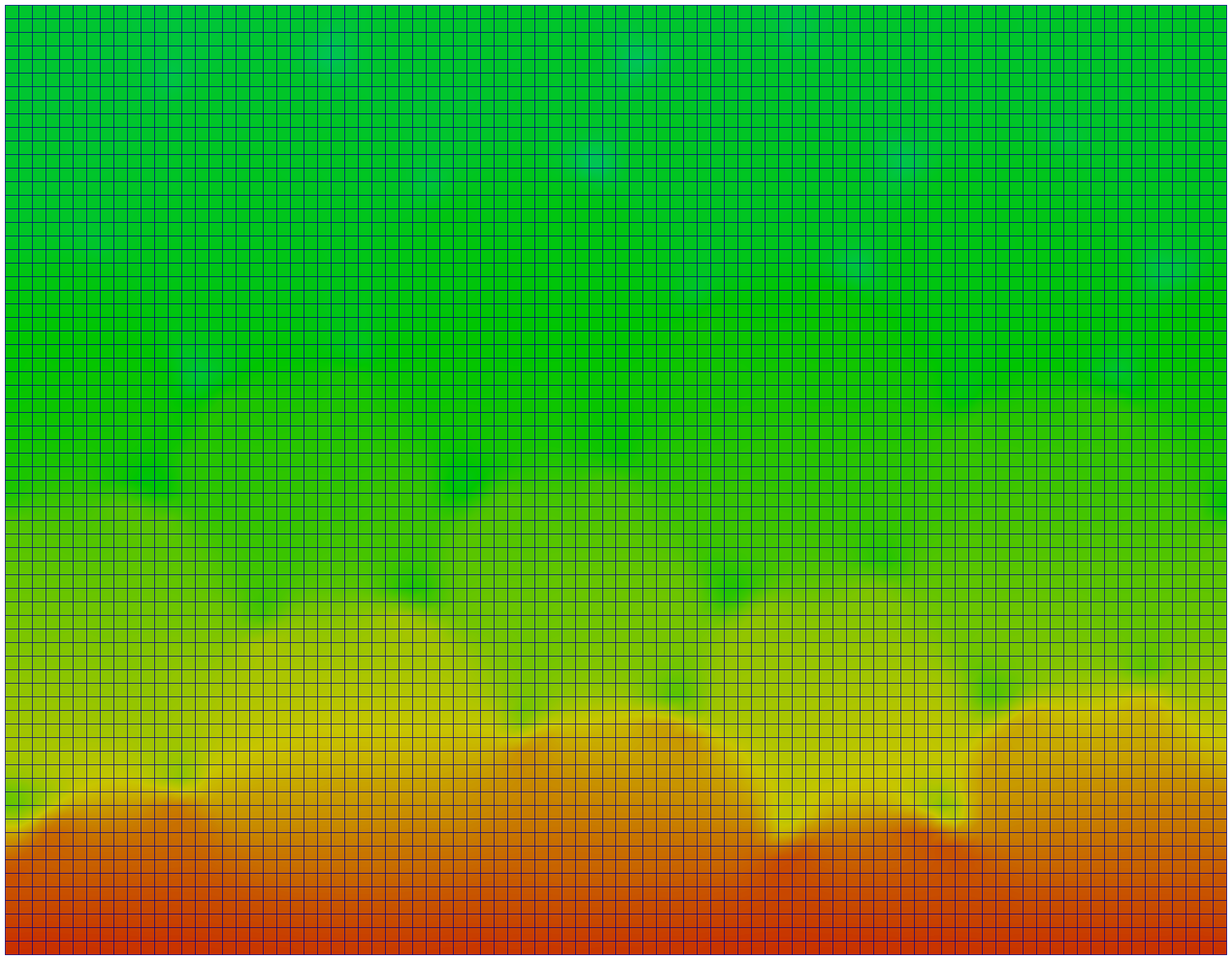}
  \caption{}
 \end{subfigure}
 \begin{subfigure}[b]{0.66\figWidth}
  \includegraphics[height = 0.75\figWidth, angle=180]{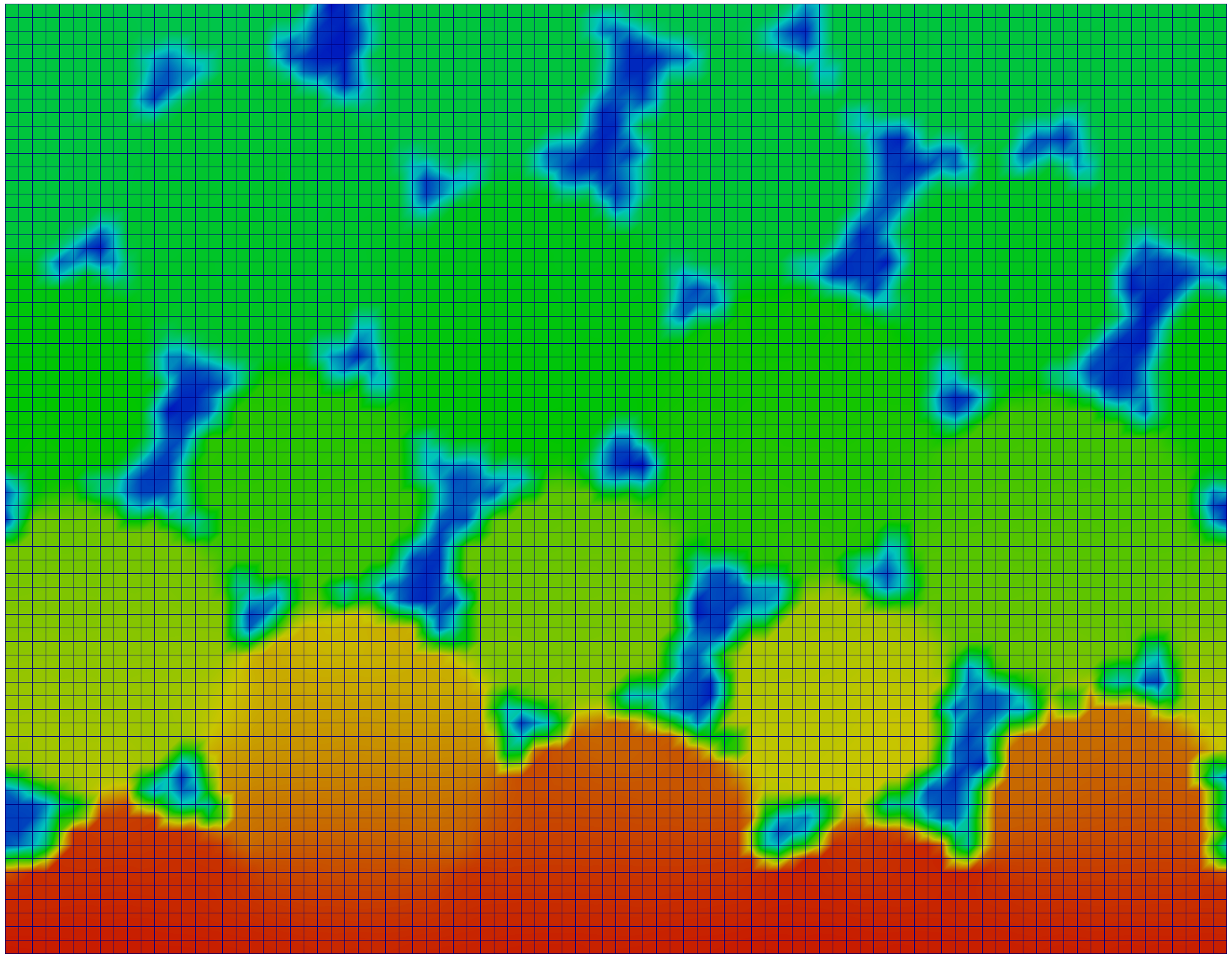}
  \caption{}
 \end{subfigure}
 \begin{subfigure}[b]{0.66\figWidth}
	%
	%
\includegraphics[width=1.1\columnwidth]{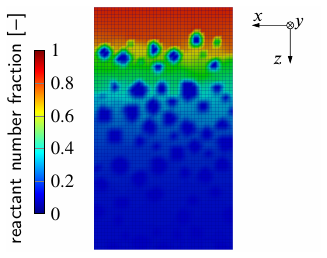}
   \caption{}
 \end{subfigure}
\caption{Steady-state reactant number fraction at $p_{\text{react}}=10^{-2}$ in (a) the hexagonal macropore support, (b) the carbon-replica support, and (c) the porous-particle support. The number fraction is evaluated within each collision cell. Cross-sections pass through the center of each domain and are normal to the $y$-axis.}
\label{fig:concentration_fields}
\end{figure}

To examine how the pore structures affect reactant penetration and surface utilization, we compare the steady-state concentration fields at $p_{\text{react}}=10^{-2}$. The central cross-sections in \cref{fig:concentration_fields} reveal substantial differences between the supports. Reactants penetrate further into the hexagonal macropore and carbon-replica structures, whereas the porous-particle packing exhibits stronger depletion toward the lower part of the domain. At this reaction probability, a larger portion of the deeper pore space therefore remains supplied with reactants in the two macroporous structures.

\begin{figure}[pos=htbp]
  \centering
  \includegraphics[width = \figWidth]{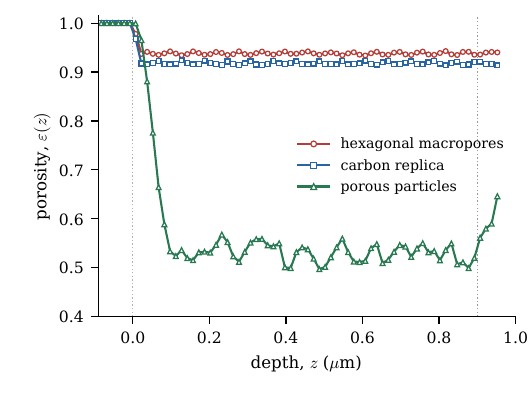}
\caption{Porosity averaged over transverse slices of thickness $15\,\mathrm{nm}$ as a function of depth $z$ below the \TP{6}{fixed reference plane defining the nominal upper support surface. The gradual decrease near $z=0$ reflects the increasing solid fraction in the upper part of the porous-particle packing.} The increase in porosity near the lower domain boundary motivates restricting the integrated performance comparison to $0\leq z\leq0.9\,\mu\mathrm{m}$ for all supports. The dotted vertical lines mark the boundaries of this evaluation region.}
  \label{fig:porosity_z}
\end{figure}

The porosity profiles in \cref{fig:porosity_z} provide structural context for this comparison. The hexagonal macropore and carbon-replica supports have overall porosities above $0.9$, while the porous-particle packing has a porosity of approximately $0.56$. These structures consequently differ in both pore arrangement and solid fraction. Their performance comparison should therefore be understood as a comparison of complete support architectures rather than an isolated test of pore connectivity at fixed porosity.

Near the lower boundary, the porosity of the porous-particle packing increases distinctly for $z>0.9\,\mu\mathrm{m}$. This boundary-related variation motivates the common evaluation region introduced in \cref{sec:normalization}. 
All integrated reaction rates, \TP{2}{surface areas,} and solid volumes are evaluated over $0\leq z\leq0.9\,\mu\mathrm{m}$, ensuring that the same depth is considered for each support.

\TP{3}{The specific surface-area profiles in \cref{fig:surface-area-profiles} distinguish the amount of available interface from the porosity. Within the common evaluation region, the accessible surface area per total volume is approximately $30.5$--$30.6$, $39.1$, and $44.5\,\mu\mathrm{m}^{-1}$ for the hexagonal macropore, carbon-replica, and porous-particle supports, respectively. The corresponding values per solid volume are approximately $499$, $482$, and $101\,\mu\mathrm{m}^{-1}$. Thus, the porous-particle packing provides the largest surface area per total volume, whereas the hexagonal and carbon-replica supports provide substantially more surface area per solid volume.
\begin{figure}[pos=htbp]
  \centering
  \includegraphics[width=\columnwidth]{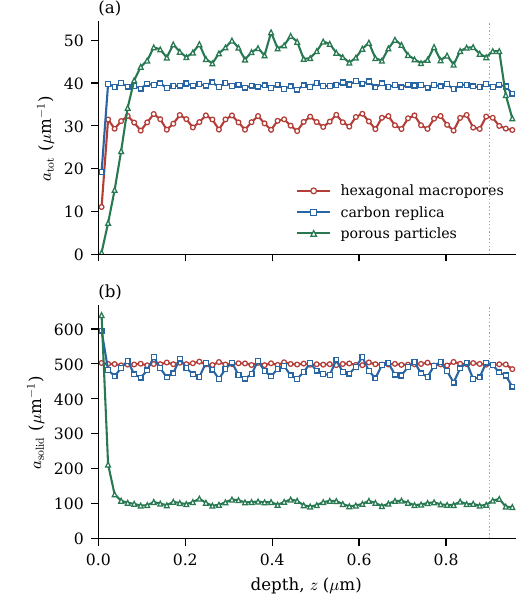}
  \caption{\TP{3}{Inlet-accessible surface area per (a) total slice volume and (b) solid slice volume as a function of depth. Slices have a thickness of $15\,\mathrm{nm}$. Curves show upper estimates, and the narrow shaded bands span the estimated unresolved contribution to inlet accessibility. The dotted vertical line marks the end of the common evaluation region at $z=0.9\,\mu\mathrm{m}$.}}
  \label{fig:surface-area-profiles}
\end{figure}
}

\begin{figure}[pos=htbp]
  \centering
  \includegraphics[width = \figWidth]{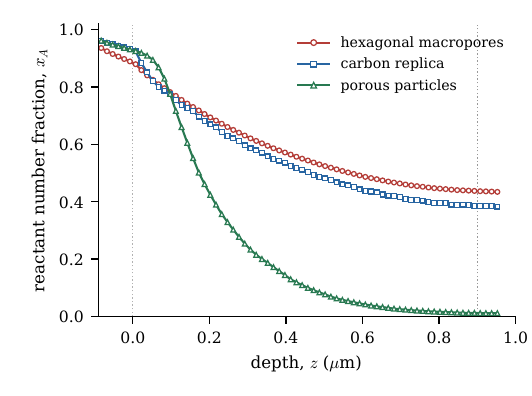}
\caption{Steady-state reactant number fraction in transverse slices as a function of depth at $p_{\text{react}}=10^{-2}$. Within each slice, particle counts are summed before forming the ratio in \cref{eq:reactant-fraction}. \TP{6}{The dotted vertical lines mark the reference plane $z=0$ and the lower boundary of the common evaluation region at $z=0.9\,\mu\mathrm{m}$.}}
  \label{fig:concentration_z}
\end{figure}

The concentration profiles averaged over transverse slices (\cref{fig:concentration_z}) confirm the differences visible in the cross-sections. The porous-particle support exhibits lower reactant concentrations in the deeper region, consistent with stronger limitations on reactant supply relative to consumption. The shorter mean free path reported in \cref{tab:transport} provides complementary evidence of more frequent collisions, although the concentration profiles reflect the combined effects of transport and reaction rather than transport alone.

\begin{figure}[pos=htbp]
  \centering
  \includegraphics[width = \figWidth]{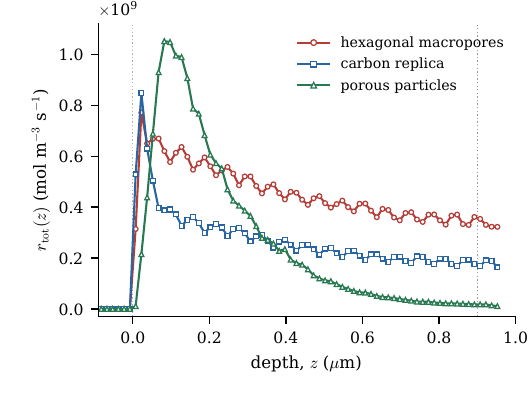}
\caption{Steady-state reaction rate per total slice volume as a function of depth at $p_{\text{react}}=10^{-2}$. \TP{6}{The fixed reference plane $z=0$ lies $90\,\mathrm{nm}$ below the upper domain boundary for all three supports. The dotted vertical lines mark this plane and the lower boundary of the common evaluation region at $z=0.9\,\mu\mathrm{m}$.}}
  \label{fig:reaction_rate_z}
\end{figure}

The corresponding reaction-rate profiles are shown in \cref{fig:reaction_rate_z}. Both the hexagonal macropore and carbon-replica supports exhibit a pronounced maximum near the upper surface, where reactants first encounter the porous solid. Reactions nevertheless extend into the support, and the rates in the deeper region exceed those of the porous-particle packing. The hexagonal macropore support achieves the highest integrated reaction rate per total volume at this reaction probability.

These profiles show how reactant penetration and the spatial distribution of surface reactions differ between the supports at $p_{\text{react}}=10^{-2}$. We next examine how their integrated productivity and relative ranking change across the full range of surface reactivities.

\subsection{Reactivity-dependent volumetric performance}
\label{sec:volumetric-performance}

\begin{figure}[pos=htbp]
  \centering
  \includegraphics[width = \figWidth]{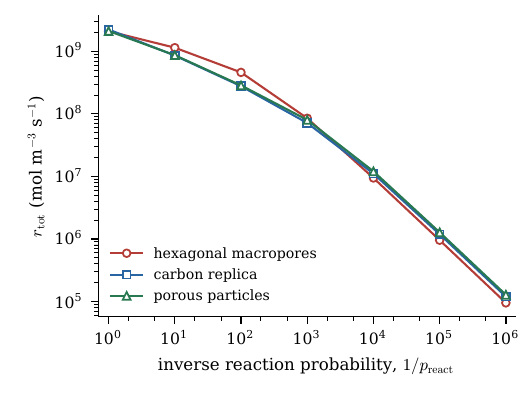}
\caption{Integrated steady-state reaction rate per total support volume as a function of inverse surface reaction probability. Rates are evaluated within $0\leq z\leq0.9\,\mu\mathrm{m}$. Surface reactivity decreases from left to right.}
  \label{fig:reaction_rate_volume}
\end{figure}
The integrated reaction rates per total volume are shown in \cref{fig:reaction_rate_volume} over the investigated range of surface reaction probabilities. Although the reaction rate increases with $p_{\text{react}}$ for all three supports, their relative performance changes. The hexagonal macropore support provides the highest volumetric rate over an intermediate range of reactivities, including $p_{\text{react}}=10^{-2}$. At low reactivity, the carbon-replica and porous-particle supports outperform it. At the highest investigated probability, $p_{\text{react}}=1$, the carbon-replica support also gives a slightly higher volumetric rate than the hexagonal macropore support.

\begin{figure}[pos=htbp]
  \centering
  \includegraphics[width = \figWidth]{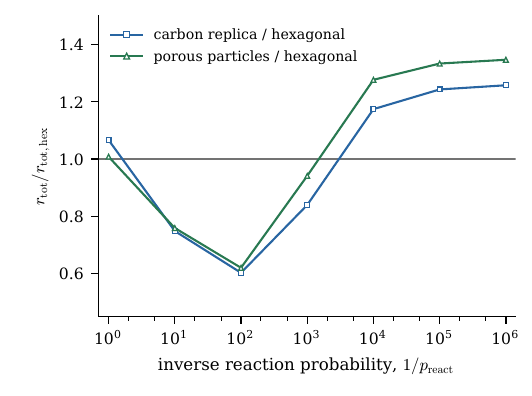}
\caption{Ratios of integrated reaction rates per total volume for the three supports. The horizontal line at unity indicates equal performance. \TP{2}{Symbols denote the sampled reaction probabilities; connecting lines are guides to the eye.} Surface reactivity decreases from left to right.}
  \label{fig:reaction_rate_ratio}
\end{figure}
The rate ratios in \cref{fig:reaction_rate_ratio} highlight these changes in ranking. Near $p_{\text{react}}=10^{-2}$, the volumetric rates of the carbon-replica and porous-particle supports are approximately $60\%$ of that of the hexagonal macropore support. At $p_{\text{react}}=10^{-6}$, they instead exceed the hexagonal support by approximately $26\%$ and $35\%$, respectively. The crossover occurs between the sampled probabilities $10^{-3}$ and $10^{-4}$. The lines connecting the data indicate the trend and do not establish a precise crossover probability.

At low reaction probability, molecules can undergo many wall encounters before conversion. Reactant depletion is consequently weaker, and reactive surfaces deeper within the support can contribute more effectively. Under these conditions, the benefit of maintaining rapid access through large pores becomes less decisive relative to the frequency of encounters with reactive surfaces. The higher rates of the carbon-replica and porous-particle supports are consistent with this shift in the balance between transport and surface reaction.

At intermediate reactivity, stronger reactant consumption makes sustained access to internal surfaces increasingly important. The concentration and reaction profiles in \cref{sec:spatial-reaction} illustrate this regime at $p_{\text{react}}=10^{-2}$. The hexagonal macropore support combines reactant penetration with a distribution of reactive surfaces that yields the highest volumetric rate among the three structures.

At $p_{\text{react}}=1$, every encounter of a reactant molecule with the solid surface causes conversion. Performance then depends strongly on access to the first reactive surfaces encountered from the inlet, rather than on utilization of the full internal surface. The slight advantage of the carbon replica at this endpoint shows that the intermediate-reactivity ranking cannot be extrapolated to arbitrarily fast surface reactions.

The substantial differences between the volumetric rates of the hexagonal macropore and carbon-replica supports contrast with their nearly identical mean free paths (\cref{tab:transport}), demonstrating the limitations of this average descriptor for predicting their relative performance.

\subsection{Productivity per solid volume}
\label{sec:solid-performance}

\begin{figure}[pos=htbp]
  \centering
  \includegraphics[width = \figWidth]{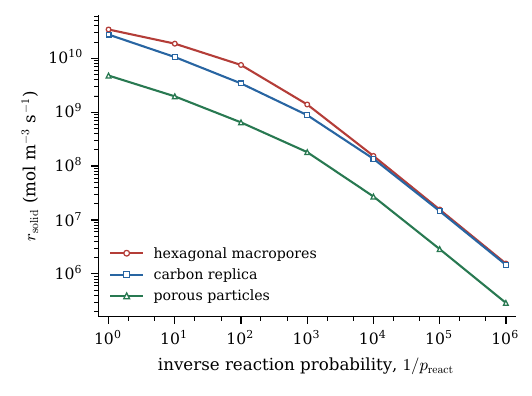}
\caption{Integrated steady-state reaction rate per solid volume as a function of inverse surface reaction probability. Reaction counts and solid volumes refer to the same evaluation region, $0\leq z\leq0.9\,\mu\mathrm{m}$.}
  \label{fig:reaction_rate_catalyst}
\end{figure}

Normalizing the reaction rate by solid volume gives a different ranking (\cref{fig:reaction_rate_catalyst}). The hexagonal macropore support \TP{2}{has the highest computed rate per solid volume at all sampled reaction probabilities. Its advantage over the carbon replica is pronounced at intermediate reactivity, reaching a factor of approximately $2.20$ at $p_{\text{react}}=10^{-2}$, but decreases to approximately $5\%$ at $p_{\text{react}}=10^{-6}$. The small separation at low reactivity should not be interpreted as statistically established superiority without corresponding uncertainty estimates.}

The relation between the two performance measures follows directly from their definitions:
\begin{equation}
  r_{\text{solid}}
  =\frac{r_{\text{tot}}}{1-\overline{\varepsilon}_{\text{eval}}},
  \qquad
  \overline{\varepsilon}_{\text{eval}}
  =\frac{1}{L_{\text{eval}}}  \int_0^{L_{\text{eval}}}\varepsilon(z)\,\mathrm{d}z.
  \label{eq:normalization-relation}
\end{equation}
Here, $\overline{\varepsilon}_{\text{eval}}$ denotes the average porosity within the evaluation region. The hexagonal macropore support contains the smallest solid fraction, so its reaction rate is obtained with less support material per occupied volume. Conversely, the higher volumetric productivity of the porous-particle support at low reactivity does not compensate for its substantially larger solid fraction when productivity is measured per solid volume.

\TP{3}{The contribution of surface availability can be distinguished from the reaction flux sustained on that surface by writing
\begin{equation}
  r_{\text{solid}}
  =a_{\text{solid}}\,\overline{j}_{\text{react}},
  \qquad
  \overline{j}_{\text{react}}
  =\frac{\dot{n}_{\text{react}}}{A_{\text{acc}}},
  \label{eq:surface-productivity}
\end{equation}
where $\overline{j}_{\text{react}}$ is the area-averaged molar reaction flux. The hexagonal and carbon-replica supports differ by only approximately $4\%$ in accessible surface area per solid volume. At $p_{\text{react}}=10^{-2}$, however, the hexagonal support achieves an area-averaged reaction flux approximately $2.12$ times that of the replica. Its productivity advantage therefore cannot be explained by the amount of available surface alone and is consistent with differences in reactant supply to that surface under the common reaction rule. At low reactivity, the computed area-averaged fluxes become similar, and the smaller productivity difference mainly reflects the difference in surface area per solid volume.
}

These measures address different design objectives. The rate per total volume is relevant when the available reactor space is limiting. The rate per solid volume describes efficient use of support material. Conversion to a mass-based measure additionally requires the support density, while productivity per mass of active catalyst requires information about catalyst loading. Neither follows from the solid-volume normalization alone.

Taken together, the results show that the preferred support depends on both surface reactivity and the chosen performance measure. For the structures and reaction model considered here, the hexagonal macropore support \TP{2}{gives the highest computed productivity per solid volume at all sampled reaction probabilities}, while its advantage in volumetric productivity is restricted to an intermediate range of surface reactivities.

\section{Conclusions}
\label{sec:conclusions}

We used particle-based simulations to compare transport and surface reactions in three experimentally inspired bimodal porous supports: a hexagonal macropore structure, its carbon-replica counterpart, and a packing of porous particles. Applying a common surface reaction model over six orders of magnitude in reaction probability revealed that the preferred architecture depends on both surface reactivity and the criterion used to assess performance.

The hexagonal macropore support provides the highest reaction rate per total volume over an intermediate reactivity range. At low reactivity, the carbon-replica and porous-particle supports achieve higher volumetric rates, while the carbon replica also has a slight advantage at unit reaction probability. 
By contrast, the hexagonal macropore support gives the highest \TP{2}{computed rate per solid volume at all sampled reaction probabilities}. This structure is therefore particularly noteworthy: although inspired by an intermediate silica framework used to produce a carbon replica \citep{Chai2004}, 
\TP{2}{its computed productivity per solid volume exceeds that of the replica, with the largest difference at intermediate reactivity.}
\TP{3}{The surface-area analysis further shows that the intermediate-reactivity advantage of the hexagonal support over the carbon replica persists after normalization by accessible area, despite their similar surface areas per solid volume.}

The comparison also shows that similar mean free paths can coexist with substantially different reaction rates, so this average transport descriptor alone does not determine the preferred support. The reactivity-dependent ranking is consistent with previous studies of hierarchical porous catalysts \citep{WangCoppens2010,Sadeghi2017,Moghaddam2020,Hwang2021}; the present results additionally demonstrate how the ranking depends on whether productivity is referred to total or solid volume.

These findings concern complete support architectures, which differ in porosity, surface arrangement, and pore connectivity. The contributions of these features are not isolated. Moreover, the common reaction probability compares structural performance under identical reaction rules rather than the chemical activities of different support materials. Surface-specific kinetics, adsorption, catalyst loading, thermal effects, and changes in support thickness or inlet conditions may alter the ranking in a particular application. The mean-free-path-based transport estimates should likewise be understood as comparative kinetic descriptors rather than independently determined macroscopic diffusivities.

Within this scope, the results provide a clear design implication: catalyst supports should be compared at the relevant surface reactivity and against an explicitly stated performance objective. Productivity within a given reactor volume and efficient use of support material are distinct criteria, and selecting a support requires considering both.

\section*{Funding}
This work was funded by the Deutsche Forschungsgemeinschaft (DFG, German Research Foundation) -- project number 443187857 (grant PO 472/42-1). The funder had no involvement in the study design, analysis and interpretation of the results, preparation of the manuscript, or decision to submit it for publication.

\section*{Declaration of competing interest}
The authors declare no financial or personal relationships that could have influenced the research presented in this article.

\section*{Data availability}
The simulation data underlying the results presented in this article are available from the corresponding author upon request. 

\printcredits

\bibliographystyle{cas-model2-names}
\bibliography{Funkenbusch}



\end{document}